\pdfoutput=1
\documentclass[10pt,twocolumn,a4paper]{article}
\usepackage[a4paper,top=20mm,bottom=22mm,left=16mm,right=16mm,columnsep=6mm]{geometry}
\usepackage[T1]{fontenc}
\usepackage{lmodern}
\usepackage{xcolor}
\usepackage[numbers,sort&compress]{natbib}
\usepackage{amsmath,amssymb}
\usepackage{algorithmic}
\usepackage{graphicx}
\usepackage{subcaption}
\usepackage{textcomp}
\usepackage{siunitx}
\usepackage{multirow}
\usepackage{placeins}
\usepackage{authblk}
\usepackage[font=small,labelfont=bf,labelsep=period]{caption}
\usepackage[small,compact]{titlesec}
\titlespacing*{\section}{0pt}{2.0ex plus 0.6ex minus 0.2ex}{0.8ex}
\titlespacing*{\subsection}{0pt}{1.6ex plus 0.5ex minus 0.2ex}{0.6ex}
\titlespacing*{\subsubsection}{0pt}{1.4ex plus 0.5ex minus 0.2ex}{0.5ex}
\usepackage[hidelinks]{hyperref}
\hypersetup{pdftitle={Model Predictive Online Trajectory Planning for Transient-Aware Energy Management of Fuel Cell Plug-in Hybrid Electric Vehicles},pdfauthor={Hikaru Hoshino, Katsuki Iwai, Katsuya Shigematsu, Eiko Furutani}}
\usepackage{cleveref}
\crefformat{equation}{Eq.\,(#2#1#3)}
\crefname{section}{Sec.}{Secs.}
\crefformat{section}{Sec.\,#2#1#3}
\Crefformat{section}{Section\,#2#1#3}
\crefname{figure}{Fig.}{Figs.}
\crefformat{figure}{Fig.\,#2#1#3}
\Crefformat{figure}{Figure\,#2#1#3}

\newcommand{\figref}[1]{Fig.\,\ref{#1}}
\newcommand{\Figref}[1]{Figure\,\ref{#1}}
\newcommand{\secref}[1]{Sec.\,\ref{#1}}
\newcommand{\Secref}[1]{Section\,\ref{#1}}
\newcommand{\tabref}[1]{Table\,\ref{#1}}

\title{\Large\bfseries Model Predictive Online Trajectory Planning for Transient-Aware Energy Management of Fuel Cell Plug-in Hybrid Electric Vehicles}
\author[1]{Hikaru Hoshino\textsuperscript{*}}
\author[2]{Katsuki Iwai}
\author[2]{Katsuya Shigematsu}
\author[1]{Eiko Furutani}
\affil[1]{Department of Engineering, University of Hyogo, Himeji 671-2280, Japan}
\affil[2]{Department of Electrical Materials and Engineering, University of Hyogo, Himeji 671-2280, Japan}
\date{}

\begin{document}
\twocolumn[
\begin{@twocolumnfalse}
\maketitle
\vspace{-1.5em}
\begin{center}
\begin{minipage}{0.88\textwidth}
\small
\noindent\textbf{Abstract.}
Energy management of Fuel Cell (FC) plug-in hybrid electric vehicles involves long-term planning of battery utilization over a trip as well as  short-term power allocation between the FC and the battery. At both time scales, existing approaches generally overlook the effects of fast FC air-supply dynamics on energy efficiency. Studies on dynamic FC control address these dynamics but typically treat the FC power demand as exogenous. To bridge this gap, this paper proposes a Nonlinear Model Predictive Control (NMPC)-based online trajectory planner that jointly optimizes short-term power allocation and FC air-supply operation while coordinating with long-term State-of-Charge (SOC) planning. To enable this coordination, a new scheme, termed Interval Discharge Coordination (IDC), is introduced, which allows the higher-level SOC planner to specify interval-level battery discharge budgets and obtain the corresponding transient-aware efficiency information. At the shorter time scale, the proposed joint optimization reduces hydrogen consumption at comparable battery utilization levels. For real-time execution of the proposed NMPC, a differential dynamic programming-based algorithm is developed by incorporating a non-uniformly spaced prediction horizon through variational-equation-based discretization, improving the trade-off between hydrogen consumption and power tracking accuracy while maintaining real-time computational feasibility.


\end{minipage}
\end{center}
\vspace{1.5em}
\end{@twocolumnfalse}
]
{\renewcommand\thefootnote{}\footnotetext{\textsuperscript{*}Corresponding author. Email: hoshino@eng.u-hyogo.ac.jp}\addtocounter{footnote}{-1}}

\section{Introduction}
\label{sec:introduction}

\subsection{Background}

Hydrogen Fuel Cell Vehicles (FCVs) offer a promising solution for sustainable transportation, particularly for long-range~\cite{Le2026} and heavy-duty applications~\cite{Sagaria2021}. %
In practical FCVs, the Fuel Cell (FC) system is typically combined with a battery to form a hybrid powertrain. 
This hybridization is essential because the FC system may experience efficiency losses and oxygen starvation during rapid load increases~\cite{Amin2014}, whereas the battery can provide fast power support.
A further extension is the FC \emph{plug-in} hybrid electric vehicle, in which the battery can also be charged from the electric grid. 
The plug-in capability increases the flexibility of energy utilization during a trip, but also makes it important to determine when and how much of the available battery charge should be used.

\subsection{Related Work}
\label{sec:related_work}

Energy management of plug-in hybrid powertrains involves decision-making at different time scales.
At the driving-cycle level, long-term battery utilization must be planned over the entire trip. 
At shorter time scales, the power demand must be allocated between the FC and the battery, while the internal dynamics of the FC system must be controlled to ensure efficient and safe operation.
These tasks have largely been addressed separately in the literature as reviewed below. 

\subsubsection{Driving-cycle-level Planning}
\label{sec:cycle-level}

In plug-in hybrid vehicles, a central task of long-term energy management is to generate a State-of-Charge (SOC) reference curve for optimally depleting battery charge over an entire trip. 
When the driving cycle is known in advance, optimal power-split is calculated using dynamic programming~\cite{vanHarselaar2019} or Pontryagin's Minimum Principle (PMP)~\cite{Kim2011}.
For online energy management, various approaches have been developed to plan battery utilization based on available driving information.
Beyond the classical charge-depleting/charge-sustaining strategy~\cite{Zhang2011}, these include prescribed SOC trajectories~\cite{Lancandia2013,Gao2021}, data-driven SOC references~\cite{Zhou2020,Li2022}, and predictive approaches exploiting traffic and velocity information~\cite{Sun2017,Chen2020,Pulvirenti2023,Wei2023,Piras2024}.
Many of these approaches employ the Equivalent Consumption Minimization Strategy (ECMS)~\cite{Paganelli2002}, which enables computationally efficient online power allocation by converting battery energy into an equivalent hydrogen cost.
More recently, Artificial Intelligence (AI)-assisted approaches, including Reinforcement Learning (RL), have also been investigated to adapt energy allocation to complex driving conditions~\cite{Sun2020,Li2022:RL,Yang2024}.
Despite these advances, driving-cycle-level energy management generally relies on steady-state FC characteristics to evaluate the efficiency of battery utilization.
However, FC efficiency can vary significantly during transients associated with vehicle acceleration and deceleration, and neglecting these variations may lead to suboptimal battery utilization~\cite{Piras2024}.

\subsubsection{Dynamic Control of FC Systems}
\label{sec:review_control_design}

At a shorter time scale, significant efforts have been made to improve the efficiency of FC systems through dynamic control, as reviewed in~\cite{Yang2022}.
Among the various subsystems, the air supply system plays a critical role because rapid increases in FC power require a corresponding increase in reactant supply.
While hydrogen flow can be regulated rapidly from a pressurized supply, oxygen delivery is limited by the dynamics of the compressor and supply manifold.
Insufficient air response may therefore cause temporary oxygen starvation, leading to voltage drops and associated efficiency losses, as well as potential degradation of the FC membrane~\cite{Pukrushpan2004}.
To address this issue, air flow controllers have been developed using adaptive control~\cite{Han2017}, sliding mode control~\cite{Liu2019}, and Model Predictive Control (MPC)~\cite{Arce2010,Ouyang2017,Neisen2020}.
However, these approaches typically treat the FC power command as exogenous and focus on regulating the air supply to realize the prescribed FC operation.
Consequently, the power split between the FC and the battery is not optimized within these dynamic control frameworks.

\subsubsection{Short-term Power Allocation}
\label{sec:review_allocation}

Existing approaches to short-term power allocation between the FC and the battery can be broadly classified into rule-based and MPC-based approaches.
A widely used rule-based strategy is frequency decoupling~\cite{Liu2008,Kasimalla2018}, which assigns low-frequency components of the power demand to the FC and high-frequency components to the battery.
This approach is simple and protects the FC from rapid load variations, but the power split is determined by a prescribed filter rather than by explicit optimization.
MPC-based approaches, in contrast, optimize the power allocation while accounting for system constraints and predicted demand.
Since such optimization must be performed in real time, simplified models are commonly employed.
For example, frequency-decoupling concepts have been incorporated into linear MPC using first-order approximations of the FC and battery dynamics~\cite{Amin2014}, while other studies have employed linear or reduced-order models~\cite{Vahidi2006,Arce2009,Quan2021}.
More sophisticated models have also been introduced through Nonlinear MPC (NMPC), including recurrent-neural-network-based FC models~\cite{Pereira2021}, thermal dynamics of the FC and battery~\cite{Anbarasu2022}, and LPV models accounting for operating-point variations~\cite{Jia2023}.
However, these studies do not explicitly incorporate FC air-supply dynamics into power allocation.

\subsection{Research Gap and Contributions}

The above review reveals a common limitation of existing energy management approaches: neither driving-cycle-level energy planning nor short-term power allocation explicitly incorporates fast FC air-supply dynamics.
Although studies on dynamic FC control address these dynamics, the FC power demand is treated as exogenous.
To address this research gap, this paper discusses how to construct a hierarchical energy management architecture that incorporates the dynamic characteristics of the FC system into both driving-cycle-level energy planning and short-term power allocation.
The central idea is to introduce an online trajectory planner that jointly optimizes FC-battery power allocation and FC air-supply operation while working in coordination with a higher-level SOC planner.
There are two major challenges in realizing this concept.
One is to establish coordination between the two planners so that the effects of fast FC dynamics on energy efficiency can be reflected in long-term planning without explicitly modeling these dynamics at the higher level.
The other is to realize short-term trajectory optimization in real time despite the computational burden of resolving fast nonlinear FC dynamics over a sufficiently long prediction horizon.
To address these challenges, this paper makes two main contributions.

First, we introduce the concept of \emph{Interval Discharge Coordination (IDC)}, a new coordination mechanism for hierarchical energy management that enables long-term energy planning to reflect the effects of fast FC air-supply transients.
In conventional hierarchical approaches, the higher-level planner determines an SOC reference trajectory based on steady-state FC characteristics, and the lower-level controller is designed to track this reference.
This one-way coordination does not allow the effects of short-term FC operation on energy efficiency to be reflected in long-term planning~\cite{Piras2024}.
In contrast, IDC establishes bidirectional information exchange between the two levels: the higher-level planner specifies an interval-level battery discharge budget, under which the NMPC-based trajectory planner jointly optimizes FC-battery power allocation and air-supply operation.
By quantifying the relationship between battery utilization and hydrogen consumption under the nonlinear FC dynamics, the lower-level planner in turn provides transient-aware efficiency information for long-term energy planning.

Second, we develop a computationally efficient algorithm for real-time execution of the proposed NMPC.
While existing NMPC-based power allocation approaches~\cite{Pereira2021,Anbarasu2022,Jia2023} typically operate with a sampling period on the order of \SI{1}{s}, the proposed NMPC requires a much shorter sampling period of \SI{50}{ms} to capture fast FC air-supply dynamics~\cite{Ouyang2017}.
At the same time, effective battery utilization requires a sufficiently long prediction horizon.
To reconcile these requirements while maintaining computational efficiency, we extend a trajectory optimization algorithm based on Differential Dynamic Programming (DDP)~\cite{Howell2019,Plancher2017,Tassa2012} to accommodate a non-uniformly spaced prediction horizon.
This extension is realized by using variational-equation-based discretization~\cite{shigematsu2024:NOLTA}, which enables accurate computation of the state-transition Jacobians over prediction intervals of different lengths.

The effectiveness of the proposed NMPC framework is demonstrated through numerical simulations. 
Comparisons with conventional power-allocation approaches, including frequency decoupling~\cite{Liu2008,Kasimalla2018} and quasi-steady NMPC~\cite{Pereira2021,Anbarasu2022,Jia2023}, show that explicitly accounting for FC air-supply dynamics reduces hydrogen consumption under comparable battery-utilization levels (\figref{fig:hydrogen_tradeoff}). 
Moreover, the coordinated control enables the air-supply system to respond proactively to rapid load variations, indicating the potential to reduce the required battery power rating or the need for additional high-power energy storage devices (\figref{fig:three_method_waveforms}). 
An Urban Dynamometer Driving Schedule (UDDS)~\cite{EPA:UDDS}-based driving scenario further demonstrates improved battery utilization with an extended prediction horizon while maintaining computation within the \SI{50}{ms} controller sampling period (Figs.\,\ref{fig:udds_tradeoffs} and~\ref{fig:udds_waveforms}).

This paper extends our preliminary conference work~\cite{Shigematsu2024:IEAcon}, which introduced the basic NMPC-based trajectory planner and interval-level battery discharge coordination. The present paper additionally provides comparative evaluations against conventional strategies, develops the non-uniform-horizon NMPC algorithm, and demonstrates its real-time computational feasibility under a UDDS-based driving scenario.

\subsection{Organization}

The remainder of this paper is organized as follows.
\Secref{sec:hierarchical_architecture} introduces the proposed hierarchical energy management architecture based on the IDC concept.
Section~\ref{sec:formulation} presents the NMPC formulation for the online trajectory planner.
Section~\ref{sec:algorithm} describes the proposed trajectory optimization algorithm for real-time implementation.
Section~\ref{sec:simulation} demonstrates the effectiveness of the proposed method through numerical simulations. 
Finally, Section~\ref{sec:conclusion} concludes the paper.

\section{Proposed Hierarchical Architecture}
\label{sec:hierarchical_architecture}

\begin{figure}[!t]
    \centering
    \includegraphics[width=0.9\linewidth]{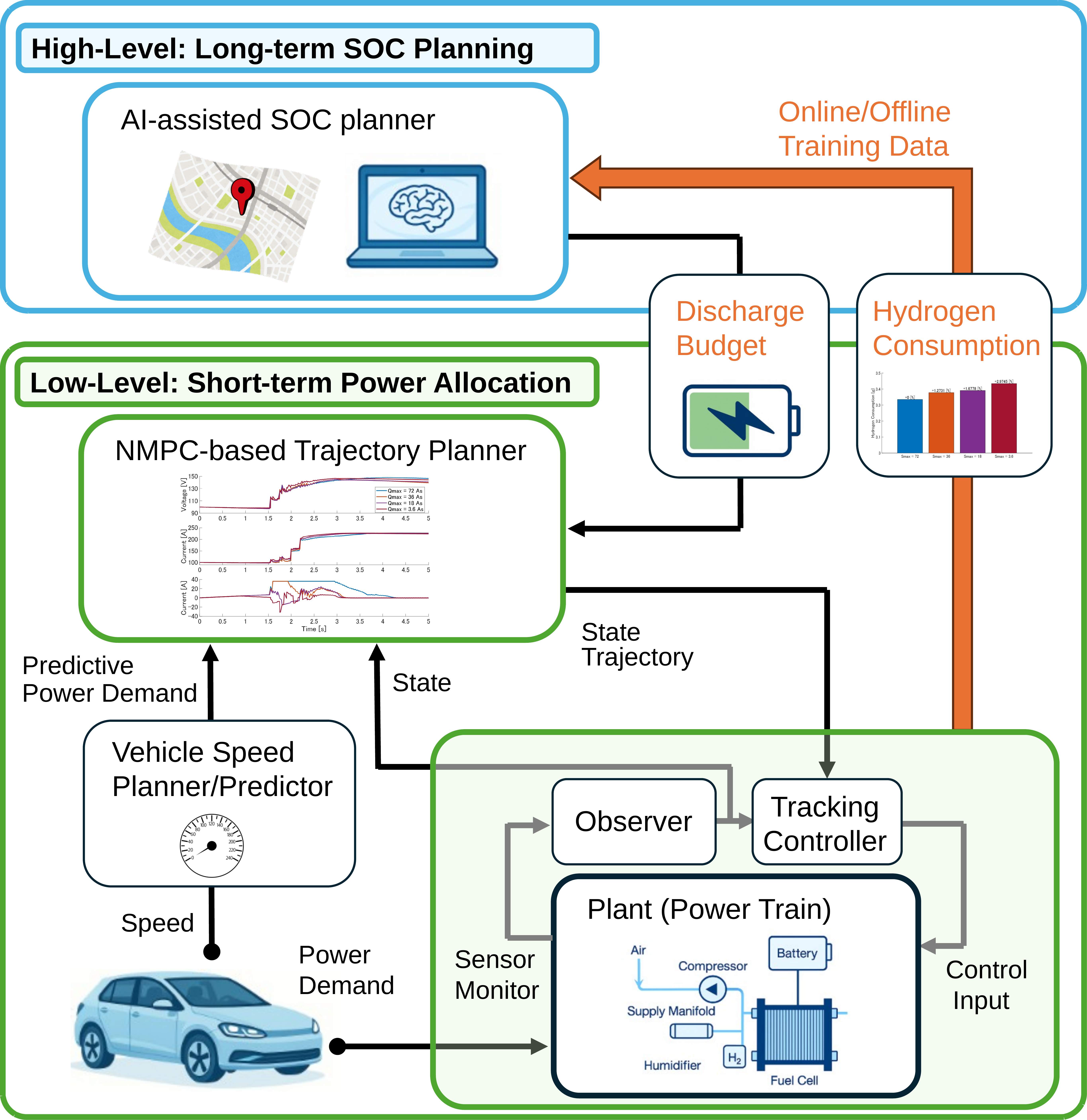}
    \caption{Proposed hierarchical energy management architecture}
    \label{fig:control_structure}
\end{figure}

The hierarchical energy management architecture considered in this study is illustrated in \figref{fig:control_structure}. 
It consists of a high-level SOC planning module and a low-level power allocation module operating together with the physical powertrain system. 
At the high level, an AI-assisted SOC planner determines battery utilization over the driving horizon based on traffic information and predicted driving conditions. 
At the lower level, an NMPC-based trajectory planner computes the short-term power allocation between the FC system and the battery while accounting for the nonlinear FC dynamics and operational constraints.
The trajectory planner uses predictive power demand derived from anticipated vehicle speed. 
Such future speed information may be obtained from vehicle-speed prediction methods~\cite{Quan2021,Zhou2022} or directly from a speed-planning module. 
The latter is becoming increasingly relevant with the development of autonomous driving, where future vehicle motion is explicitly planned and can therefore be coordinated with energy management~\cite{Hosseini2025}. 
The resulting trajectory is then tracked by feedback controllers using estimated system states.
A state observer is required to estimate system states that are not directly measurable, for which nonlinear observer designs are available for both FC systems~\cite{Ouyang2017} and batteries~\cite{Ouyang2014}.

The key idea of the proposed hierarchical architecture is the IDC, which defines the interface between the high-level SOC planner and the low-level NMPC-based trajectory planner. 
In conventional hierarchical NMPC-based energy management~\cite{Pereira2021,Anbarasu2022,Jia2023}, the lower-level controller tracks an SOC reference while balancing fuel consumption through weighting terms. 
Since the SOC reference is typically planned using steady-state or quasi-static FC characteristics, fast FC transients are not explicitly reflected. 
In contrast, IDC specifies an allowable battery discharge budget for each driving interval. 
The NMPC-based trajectory planner then determines when and how the allocated battery discharge should be used within the interval while accounting for the nonlinear FC dynamics and operational constraints.
By varying the interval-level discharge budget, the low-level NMPC quantifies the relationship between battery discharge and hydrogen consumption while accounting for fast FC dynamics. 
Data collected under different driving conditions can be used to train the high-level SOC planner to allocate battery discharge across intervals. This enables transient-aware long-term planning without explicitly modeling fast FC dynamics at the higher level, unlike existing approaches based on quasi-static FC models~\cite{Sun2017,Sun2020,Chen2020,Pulvirenti2023,Li2022,Wei2023,Piras2024}.

\section{Design of Online Trajectory Planner}
\label{sec:formulation}

This section presents the design of the online trajectory planner that constitutes the core component of the proposed hierarchical architecture.
Based on the FC-battery system model introduced in \secref{sec:model}, we formulate the proposed NMPC problem in \ref{sec:nmpc_formulation}.

\subsection{Model of FC and Battery Systems} 
\label{sec:model}

\begin{figure}[t]
    \centering
    \includegraphics[width=0.9\linewidth]{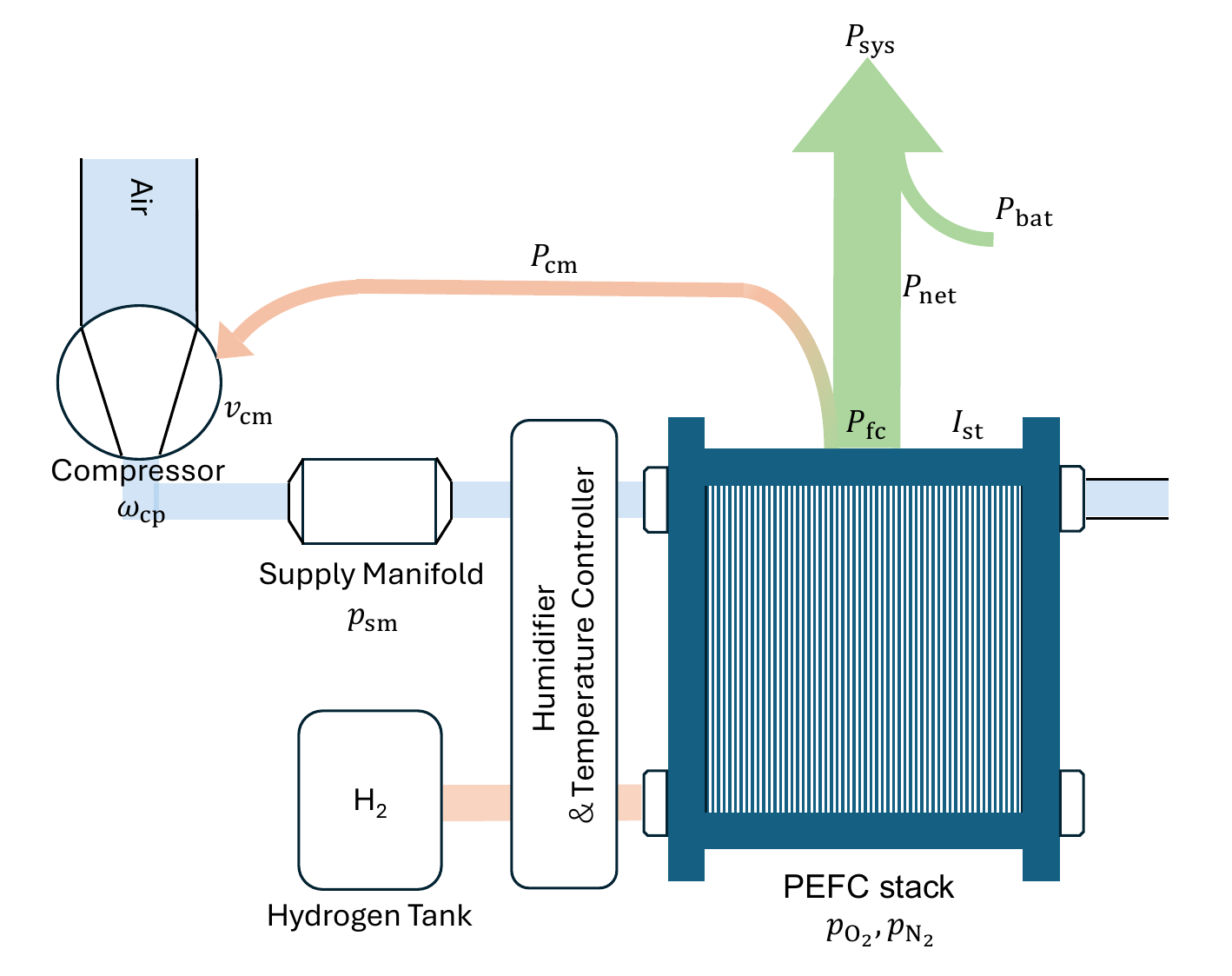}
    \caption{Schematic diagram of the fuel cell system}
    \label{fig:fc_system}
\end{figure}

\Figref{fig:fc_system} shows the structure of the FC system, which consists of a Polymer Electrolyte FC (PEFC) stack, 
the air supply subsystem including a compressor and a supply manifold, the hydrogen tank, and the humidifier and temperature controller~\cite{Pukrushpan2004}. 
Among them, the air supply system, which provides oxygen to the PEFC stack, is crucial for the purpose of energy management, since air compressors can consume up to $\SI{30}{\%}$ of the FC power during rapid increase in the air flow~\cite{Vahidi2006}. 
More importantly, there is a challenge that oxygen could be depleted when the stack current increases rapidly.
This oxygen starvation results in a rapid drop of the stack voltage and even reduces the lifetime of the fuel cell membrane. 
However, the air supply rate is limited by the supply manifold dynamics, and centrifugal compressors are susceptible to surge and choke, which limits the efficiency and performance of the compressor~\cite{Vahidi2006}. 

In this study, we use a control-oriented model of PEFC systems proposed in~\cite{Suh2006}.
This model describes essential dynamics of the air flow into the cathode of the PEFC. 
It is assumed that a fast Proportional-Integral (PI) controller ideally regulates the hydrogen flow to the anode to match the oxygen flow, which means that the hydrogen is supplied from a compressed tank timely and a quasi-steady state is achieved. 
It is also assumed that humidity and temperature are regulated to their desired levels, and the model does not consider the effect of temperature or humidity fluctuations. 
This assumption does not significantly limit the validity of our approach, since temperature and humidity dynamics evolve on a much slower time scale than the FC power dynamics, and their effects can be regarded as slow parameter variations that may be handled by the upper-level SOC planner.

For the design of the proposed online trajectory planner, the FC system model combined with a battery system model~\cite{Chen2006} is represented by a nonlinear state-space equation: 
\begin{equation} \label{eq:state_equation}
\dot{x} = f(x,u)
\end{equation}
where the state vector $x$ is defined as  
\begin{align}
  x &= [x_1, x_2, x_3, x_4, x_5, x_6, x_7, x_8]^\top \notag \\
         & 
         := [ 
            \underbrace{ p_\mathrm{O_2}, p_\mathrm{N_2} ,\omega_\mathrm{cp},p_\mathrm{sm}}_{x_\mathrm{fc}},  
            \underbrace{ v_\mathrm{soc}, v_\mathrm{s}, v_\mathrm{f} }_{x_\mathrm{bat} },  
            q_\mathrm{dis}
         ]^\top, 
\end{align}
where $x_\mathrm{fc}$ and $x_\mathrm{bat}$ stand for the state vectors for the FC and battery systems, respectively, and $q_\mathrm{dis}$ represents the accumulated battery discharge  introduced for coordinating battery usage within the IDC concept.
The FC state $x_\mathrm{fc}$ consists of $p_\mathrm{O_2}$  and $p_\mathrm{N_2}$ representing the oxygen and nitrogen partial pressures in the cathode, respectively, $\omega_\mathrm{cp}$ representing the angular speed of the compressor, and $p_\mathrm{sm}$ representing the air pressure in the supply manifold. 
The control input $u$ is given by 
\begin{align}
         u &  = [u_1, u_2, u_3]^\top := [ v_\mathrm{cm}, I_\mathrm{st}, I_\mathrm{bat}]^\top
\end{align}
where $v_\mathrm{cm}$ is the compressor motor voltage, $I_\mathrm{st}$ is the stack current, and $I_\mathrm{bat}$ is the battery current. 
The dynamics of the FC system are described by the first four elements of the vector field $f$ and given by 
\begin{align}
\hspace{-1mm} f_1(x,u) =&  c_1(-x_1 - x_2 + x_4 - c_2) -\frac{c_3 x_1 \psi_\mathrm{ca}(x_1, x_2)}{c_4 x_1 + c_5 x_2 + c_6}\notag \\&-c_7 u_2, \\
\hspace{-1mm} f_2(x) =& c_8(-x_1 - x_2 + x_4 - c_2) - \frac{c_3 x_2 \psi_\mathrm{ca}(x_1, x_2)}{c_4 x_1 + c_5 x_2 + c_6},\\
\hspace{-1mm} f_3(x,u) =& -c_9 x_3 - c_{10} x_3 \left[\left(\frac{x_4}{c_{11}}\right)^{c_{12}} - 1\right] {\psi_\mathrm{cm}}(x_3, x_4) \notag\\&+c_{13} u_1, \\
\hspace{-1mm} f_4(x) =& c_{14} \left[1 + c_{15} \left[\left(\frac{x_4}{c_{11}}\right)^{c_{12}} - 1\right]\right] \notag \\& \times \left[\psi_\mathrm{cm}(x_3, x_4) - c_{16}(-x_1 - x_2 + x_4 - c_2)\right], 
\end{align}
where the meaning and values of the parameters $c_i$ for $i=1,\dots 16$ and the representation of the function $\psi_\mathrm{ca}(x_1,x_2)$ can be found in \cite{Suh2006,Talj2009}. 
The battery state $x_\mathrm{bat}$ consists of $v_\mathrm{soc}$ representing the SOC as a voltage of a fully charged capacitor $C_\mathrm{b}$, and $v_\mathrm{s}$ and $v_\mathrm{f}$ representing voltages in two RC networks in an equivalent circuit model~\cite{Chen2006}. 
The dynamics of the battery system are described by %
\begin{align}
f_5(x,u) &= -\frac{1}{R_\mathrm{sd} C_\mathrm{b}} x_5 - \frac{1}{C_b} u_3 \\
f_6(x,u) &= -\frac{1}{R_\mathrm{s}(x_5) C_\mathrm{s}(x_5)} x_6 + \frac{1}{C_\mathrm{s}(x_5)} u_3 \\
f_7(x,u) &= -\frac{1}{R_\mathrm{f}(x_5) C_\mathrm{f}(x_5)} x_7 + \frac{1}{C_\mathrm{f}(x_5)} u_3 
\end{align}
where the values of the parameters $R_\mathrm{sd}$ and $C_\mathrm{b}$, and functions $R_\mathrm{s}$, $C_\mathrm{s}$, $R_\mathrm{f}$, and $C_\mathrm{f}$ are found in \cite{Chen2006}. 
Finally, the dynamics of $q_\mathrm{dis}$ are given by
\begin{align}
   f_8(u) &= u_3. 
\end{align} 

\subsection{NMPC Formulation} \label{sec:nmpc_formulation}

At each sampling instant, the trajectory planner computes the short-term power allocation between the FC and the battery by solving a nonlinear optimal control problem. 
Under the NMPC framework, control inputs are optimized over a finite prediction horizon of length $N$ based on the current system state, and only the first control input is applied to the system. 
This procedure is repeated at every sampling instant in a receding-horizon manner. 
For real-time implementation, the optimization is warm-started using an initial control sequence $\{\bar{u}^k \}_{k=0}^{N-1}$ constructed from the solution at the previous sampling instant. 
Starting from this initial sequence, the control inputs are updated by computing increments $\{\Delta u^k\}_{k=0}^{N-1}$ such that $u^k := \bar{u}^k + \Delta u^k$. 
The resulting optimal control problem solved at each sampling instant is formulated as follows:
\begin{subequations}
\begin{align}
 &\hspace{-2mm} \min~J = \sum_{k=0}^{N-1}\{l_\mathrm{ref}^k(x^k,u^k) +l_\mathrm{e}(u^k) +l_\mathrm{s}(\Delta{u^k})\}\Delta{t}^k \\
 & \mathrm{s.t.} \quad x^0 = x(0), \label{eq:initial_condition} \\
 & \hspace{8mm} x^{k+1} = F^k(x^{k}, u^{k}), \quad \forall k \in \mathcal{N}, \label{eq:transition}\\
 &\hspace{8mm}  \lambda_\mathrm{O_2}(x^k,u^k) \ge  \lambda_\mathrm{min},  \quad \forall k \in \mathcal{N}, \label{eq:const_oxygen}\\ 
 &\hspace{8mm} x_2^k \geq a_1\psi_\mathrm{cm}(x_3^k, x_4^k) + b_1,  \quad \forall k \in \mathcal{N} \label{eq:const_choke}, \\
&\hspace{8mm} x_2^k \leq a_2\psi_\mathrm{cm}(x_3^k, x_4^k) + b_2,   \quad \forall k \in \mathcal{N}, \label{eq:const_surge}\\
&\hspace{8mm} v_\mathrm{cm, {min}} \leq u_1^k \leq v_{\mathrm{cm,max}},  \quad \forall k \in \mathcal{N}, \label{eq:const_u1} \\
&\hspace{8mm} I_\mathrm{st, {min}} \leq u_2^k \leq I_{\mathrm{st,max}},  \quad \forall k \in \mathcal{N}, \label{eq:const_u2}  \\
&\hspace{8mm} I_\mathrm{bat,{cmax}} \leq u_3^k  \leq I_\mathrm{bat,{dmax}},  \quad \forall k \in \mathcal{N},  \label{eq:const_u3}
\\
&\hspace{8mm} 0 \leq x_1^k,\quad \forall k \in \mathcal{N},  \label{eq:const_p_O2} \\    
  &\hspace{8mm} p_\mathrm{atm} \leq x_1^k + x_2^k + p_\mathrm{sat}, \quad \forall k \in \mathcal{N}, \\
  &\hspace{8mm} p_\mathrm{atm} \leq x_4^k, \quad \forall k \in \mathcal{N},  \label{eq:const_p_sm}\\
&\hspace{8mm} x_8^k \leq Q_\mathrm{max},  \quad \forall k \in \mathcal{N}, \label{eq:const_Qmax}
\end{align}
\end{subequations}
where $\mathcal{N} := \{0, \dots, N-1 \} $, and $F^k$ stands for the discrete-time state transition map from step $k$ to $k+1$ obtained from the continuous-time model \eqref{eq:state_equation}. 
The parameter $\Delta t^k$ represents the time interval from step $k$ to $k+1$, allowing the prediction horizon to be discretized using non-uniform time steps as detailed in \secref{sec:algorithm}. 
The objective function consists of three terms of $l_\mathrm{ref}^k$ for the error between the total output power $P_\mathrm{sys}$ at time $k$ and the demand power $P_\mathrm{ref}^k$, $l_\mathrm{e}$ for the minimization of the FC stack current, which is proportional to the hydrogen consumption, and $l_\mathrm{s}$ for numerical stability of the NMPC algorithm, and given as \
\begin{subequations}    
\begin{align}
    & l_\mathrm{ref}^k(x,u): = W_\mathrm{ref} \{P_\mathrm{sys}(x,u)-P_\mathrm{ref}^k\}^2, \\
    & l_\mathrm{e}(u) := W_\mathrm{e} u_2,  \\
    & l_\mathrm{s}(\Delta{u}) := \Delta{u}^\top W_\mathrm{s} \Delta{u}, %
\end{align}
\end{subequations}
where $W_\mathrm{ref}$, $W_\mathrm{e}$, and $W_\mathrm{s}$ are the weights for these terms. 
The optimal control problem is subject to the initial condition \eqref{eq:initial_condition}, the system dynamics \eqref{eq:transition}, and a set of constraints that enforce physical and operational limitations of the FC-battery system.
The constraint \eqref{eq:const_oxygen} prevents oxygen starvation by imposing a lower bound $\lambda_\mathrm{min}$ on the oxygen excess ratio $\lambda_\mathrm{O_2}$. 
The constraints \eqref{eq:const_choke} and \eqref{eq:const_surge} represent the choke and surge boundaries of the compressor, respectively, where the constants $a_1$, $b_1$, $a_2$, and $b_2$ are given in~\cite{Vahidi2006}. 
The input constraints \eqref{eq:const_u1}--\eqref{eq:const_u3} specify the admissible ranges of the compressor motor voltage, stack current, and battery current, respectively. 
The constraints \eqref{eq:const_p_O2}--\eqref{eq:const_p_sm} are imposed to ensure physically meaningful pressure states. 
Finally, the constraint \eqref{eq:const_Qmax} limits the accumulated battery discharge $x_8 = q_\mathrm{dis}$. 
This constraint enforces the allowable battery usage $Q_\mathrm{max}$ specified by the upper-level SOC planner, thereby enabling coordination between the short-term trajectory planning and the long-term battery utilization strategy.

\section{NMPC Algorithm}
\label{sec:algorithm}

To enable real-time implementation of the proposed NMPC, an efficient trajectory optimization algorithm is required.
This section presents the NMPC algorithm used in this study. First, a DDP-based trajectory optimization method is introduced in \secref{sec:ddp}. Then, the discretization of the continuous-time system and the proposed non-uniformly spaced predictive-horizon NMPC are described in \secref{sec:non-uniform_MPC}.

\subsection{DDP-based Trajectory Optimization} \label{sec:ddp}

Instead of relying on general-purpose nonlinear programming solvers, this paper adopts a constrained trajectory optimization method based on DDP~\cite{Tassa2012,Plancher2017,Howell2019} and the closely related iterative Linear Quadratic Regulator (iLQR)~\cite{Li2004}. 
Although these methods were originally developed for unconstrained optimal control, recent extensions have enabled state and input constraints to be handled using techniques such as augmented Lagrangian~\cite{Plancher2017,Howell2019} and interior-point methods~\cite{Pavlov2021}. 
Owing to their computational efficiency for nonlinear trajectory optimization, DDP/iLQR methods have been widely used in robotics and autonomous systems, including dynamic legged locomotion~\cite{Chen2019,Dantec2022,Wensing2024}.

The DDP/iLQR algorithm solves the nonlinear optimal control problem by iteratively approximating it with a sequence of locally linear-quadratic subproblems.
Starting from an initial control sequence $\{\bar{u}^k\}_{k=0}^{N-1}$ and the corresponding nominal state trajectory $\{\bar{x}^k\}_{k=0}^{N}$ obtained by a forward simulation of the system dynamics \eqref{eq:transition}, the system dynamics are locally linearized around the nominal trajectory.
With the state and input deviations defined as
$\delta x^k = x^k - \bar{x}^k$ and $\delta u^k = u^k - \bar{u}^k$, the state deviation evolves according to 
\begin{align}
\delta x^{k+1} = A^k \delta x^k + B^k \delta u^k,
\end{align}
where
\begin{align}
A^k &= \left.\frac{\partial F^k}{\partial x}\right|_{(\bar{x}^k,\bar{u}^k)}, \quad
B^k = \left.\frac{\partial F^k}{\partial u}\right|_{(\bar{x}^k,\bar{u}^k)} . \label{eq:jacobian}
\end{align}
Similarly, the stage cost $\ell:=\ell_\mathrm{ref}+\ell_\mathrm{e}+\ell_\mathrm{s}$ is approximated by a second-order expansion around the nominal trajectory as
\begin{align}
\ell(x^k,u^k)
\approx &
\ell^k
+
\ell_x^{k\top} \delta x^k
+
\ell_u^{k\top} \delta u^k
 \notag \\& 
 + \frac{1}{2}
\begin{bmatrix}
\delta x^k \\
\delta u^k
\end{bmatrix}^{\top}
\begin{bmatrix}
\ell_{xx}^k & \ell_{xu}^k \\
\ell_{ux}^k & \ell_{uu}^k
\end{bmatrix}
\begin{bmatrix}
\delta x^k \\
\delta u^k
\end{bmatrix},
\end{align}
where the derivatives are evaluated at $(\bar{x}^k,\bar{u}^k)$.
Based on these local approximations, a quadratic value function
\begin{align}
V^k(x^k)
\approx
V^k
+
V_x^{k\top}\delta x^k
+
\frac{1}{2}\delta x^{k\top} V_{xx}^k \delta x^k.
\end{align}
satisfies the Bellman recursion and is propagated backward in time using dynamic programming.
This backward procedure yields a quadratic optimization problem with respect to $\delta u^k$, whose minimizer can be obtained in closed form.
The resulting locally optimal control update is given by
\begin{align}
\delta u^k =  d^k
+
K^k \delta x^k,
\end{align}
where $d^k$ and $K^k$ denote the feedforward and feedback gains. 
A forward rollout with the updated control law is then performed to generate a new nominal trajectory, where a line search on the step size is applied to ensure cost reduction. The backward and forward passes are repeated until convergence.
To handle state and input constraints, augmented Lagrangian~\cite{Howell2019} and interior-point~\cite{Pavlov2021} formulations were examined, and the augmented Lagrangian approach is adopted due to its superior robustness in the NMPC computations.
The constrained optimal control problem is transformed into an unconstrained one by augmenting the stage cost as
\begin{align}
\tilde{\ell}(x^k,u^k) = &\,
\ell(x^k,u^k)
+
\mu^{k\top} g(x^k,u^k)
\notag \\ 
& + 
\frac{\rho}{2}\left\|\max\left(0,g(x^k,u^k)\right)\right\|^2,
\end{align}
where $g(x^k,u^k)\le0$ represents the inequality constraints introduced in \secref{sec:nmpc_formulation},
$\mu^k$ represents the vector of Lagrange multipliers associated with the constraints, and $\rho>0$ is a penalty parameter.
The multipliers are updated iteratively during the optimization process, while the DDP/iLQR iterations are applied to the augmented objective.
Further details of the augmented Lagrangian DDP algorithm can be found in~\cite{Howell2019}.

\subsection{Non-uniformly Spaced Predictive-Horizon MPC}
\label{sec:non-uniform_MPC}

A sufficiently long prediction horizon is desirable for effective battery allocation because future load variations should be anticipated before the limited battery discharge budget is used. 
However, extending the prediction horizon while maintaining fine temporal resolution increases the number of optimization stages and hence the computational cost of NMPC. 
To address this trade-off, we introduce a non-uniformly spaced prediction horizon that retains fine discretization in the near future while using progressively coarser intervals farther into the horizon. 
Specifically, the prediction horizon $T_{\mathrm{pred}}$ is divided into $N$ stages with the $i$-th prediction interval $(i=1,\ldots,N)$ defined as
\begin{align}
\Delta t^i =
\frac{\exp(i/B)}{\sum_{j=1}^{N}\exp(j/B)}
\,T_{\mathrm{pred}},
\label{eq:non-uniform}
\end{align}
where $B>0$ determines the distribution of the discretization intervals.
An example of such a non-uniform horizon is provided in the numerical simulation section (\figref{fig:udds_horizon_grids}).

In the present problem, however, directly applying a non-uniformly spaced prediction horizon is not straightforward. 
The FC-battery system is described by the continuous-time nonlinear dynamics in~\cref{eq:state_equation}, whereas DDP requires the Jacobians of the corresponding discrete-time dynamics with respect to the state and control input at each prediction stage. 
With non-uniform discretization, these Jacobians must  be accurately evaluated for different interval lengths $\Delta t^i$, including relatively large intervals in the latter part of the horizon. 
Existing studies on non-uniform prediction horizons have mainly considered linear models or formulations in which discrete-time prediction models for different sampling intervals are directly available~\cite{Tan2016,Brudigam2021,Kim2021}. 
Accurate evaluation of the Jacobians required by DDP from a common continuous-time nonlinear model over varying prediction intervals has not been explicitly addressed.
 
To overcome this difficulty, we employ the variational-equation-based discretization proposed in \cite{shigematsu2024:NOLTA}. 
This approach numerically integrates the continuous-time nonlinear dynamics while simultaneously propagating their sensitivities, thereby providing the state-transition Jacobians required by DDP without relying on a coarse direct discretization.  
Since the integration interval can be specified independently at each prediction stage, the same continuous-time nonlinear model can be used to construct the Jacobians of the transition maps for all $\Delta t^i$ in \cref{eq:non-uniform}. 
By combining this discretization with DDP, the proposed NMPC realizes a non-uniform prediction horizon for nonlinear trajectory optimization, retaining fine resolution for near-term transient dynamics while extending the look-ahead without increasing the number of optimization stages.

\section{Numerical Experiments}
\label{sec:simulation}

This section evaluates the proposed trajectory planner and IDC framework through numerical simulations. 
The experiments examine (i) interval-level battery utilization under IDC, (ii) the benefit of incorporating the nonlinear FC air-supply dynamics compared with conventional power-allocation strategies, and (iii) the real-time feasibility of the proposed DDP implementation with non-uniform prediction intervals under a UDDS-based driving scenario.
The parameter settings are based on \cite{Talj2009,Ouyang2017} and summarized in \tabref{tab:parameters}.
The controller sampling period is set to $T_s=\SI{50}{ms}$ to capture the fast FC air-supply dynamics. 
This is consistent with the \SI{20}{Hz} sampling rate used for NMPC-based air-supply control in \cite{Ouyang2017} and is substantially shorter than the \SI{1}{Hz} sampling rate commonly used in NMPC-based power allocation without fast air-supply dynamics \cite{Jia2023}. 

\begin{table}[!t]
  \centering
  \caption{Parameter settings} \label{tab:parameters}
  \small\setlength{\tabcolsep}{3pt}
  \begin{tabular*}{\columnwidth}{@{\extracolsep{\fill}}p{0.54\columnwidth}ll} \hline
Number of cells in fuel cell stack & $n$ & 381 \\
Single stack cathode volume & $V_{\mathrm{ca}}$ & $0.01 \, \mathrm{m}^3$ \\
Supply manifold volume & $V_{\mathrm{sm}}$ & $0.02 \, \mathrm{m}^3$ \\
Mechanical efficiency of motor & $\eta_{\mathrm{cm}}$ & 98\% \\
Compressor efficiency & $\eta_{\mathrm{cp}}$ & 80\% \\
Motor resistance & $R_{\mathrm{cm}}$ & $0.82 \, \Omega$ \\
Compressor and motor inertia & $J_{\mathrm{cp}}$ & $5 \times 10^{-5} \, \mathrm{kg}\, \mathrm{m}^2$ \\
Torque sensitivity & $k_t$ & $0.0153 \, \mathrm{N}\mathrm{m} \mathrm{A}^{-1}$ \\
Back EMF constant & $k_v$ & $0.0153 \, \mathrm{V}\,\mathrm{s}$ \\
Air specific heat ratio& $\gamma$ & $1.4$ \\
Air specific heat & $C_p$ & $1004 \, \mathrm{J} (\mathrm{kg} \mathrm{K})^{-1}$ \\
Cathode output throttle discharge coeff. & $C_D$ & $0.0124$ \\
Cathode output throttle area & $A_T$ & $0.002 \, \mathrm{m}^2$ \\
Cathode inlet orifice & $k_{\mathrm{ca,in}}$ & $\SI{3.6}{\micro kg.(s.Pa)^{-1}}$ \\
Oxygen molar ratio at cathode inlet & $y_\mathrm{O_2,atm}$ & $0.21$\\
Temperature of the fuel cell stack & $T_{\mathrm{st}}$ & $353.15 \, \mathrm{K}$ \\
Atmospheric temperature & $T_{\mathrm{atm}}$ & $298.15 \, \mathrm{K}$ \\
Average ambient air relative humidity &$\phi_\mathrm{atm}$& $0.5$ \\
Minimum allowed compressor voltage & $v_{\mathrm{cm,min}}$ & $0 \, \mathrm{V}$ \\
Maximum allowed compressor voltage & $v_{\mathrm{cm,max}}$ & $300 \, \mathrm{V}$ \\
Minimum allowed stack current & $I_{\mathrm{st,min}}$ & $0 \, \mathrm{A}$ \\
Maximum allowed stack current & $I_{\mathrm{st,max}}$ & $616 \, \mathrm{A}$ \\
\hline
Number of parallel connections & - & 12 \\
Number of series connections & - & 45 \\
Nominal voltage of the battery & - & $48 \, \mathrm{V}$ \\
Capacity of the battery & - & $12 \, \mathrm{Ah}$ \\
Maximum allowed charging current & $I_{\mathrm{bat,cmax}}$ & $-36 \, \mathrm{A}$ \\
Maximum allowed discharging current & $I_{\mathrm{bat,dmax}}$ & $36 \, \mathrm{A}$ \\
     \hline
  \end{tabular*} \label{tab:input_parameters}
\end{table}

\subsection{Demonstration of the IDC Concept}

\begin{figure}[!t]
    \centering
    \begin{subfigure}[t]{0.95\linewidth}
        \centering
        \includegraphics[width=\linewidth]{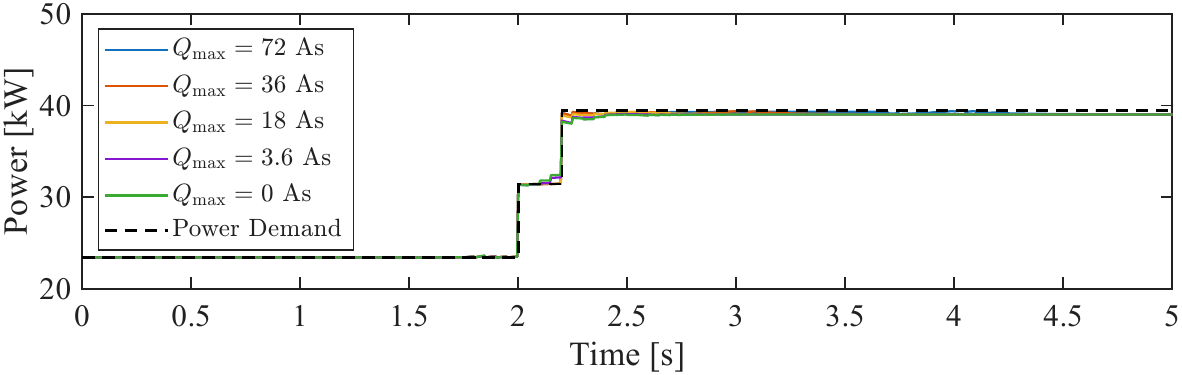}
        \caption{Supplied power $P_\mathrm{sys}$ and the reference $P_\mathrm{ref}$}
        \label{fig:step_power_tracking}
    \end{subfigure}

    \vspace{1mm}

    \begin{subfigure}[t]{0.95\linewidth}
        \centering
        \includegraphics[width=\linewidth]{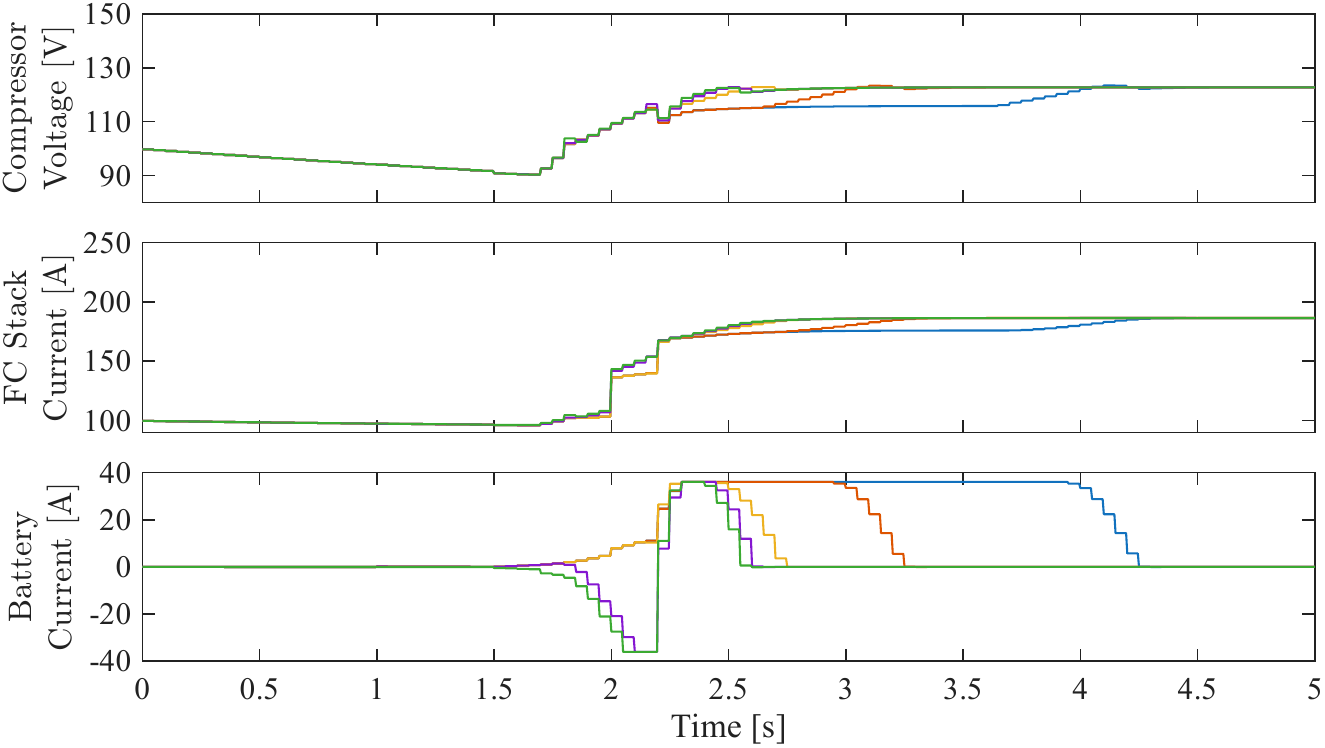}
        \caption{Time courses of the control input $u = [ v_\mathrm{cm}, I_\mathrm{st}, I_\mathrm{bat}]^\top$}
        \label{fig:step_control_inputs}
    \end{subfigure}
    \caption{System responses for different discharge limits $Q_{\max}$}
    \label{fig:Qmax_sweep_trajectory}
\end{figure}

We first illustrate the proposed IDC concept using a simple synthetic demand profile as shown in \cref{fig:step_power_tracking}, which includes  repeated step-wise load changes. 
For this illustrative experiment, a uniform prediction horizon is used with $\Delta t^i = \SI{50}{ms}$ and $N=10$, resulting in a prediction horizon of $T_{\mathrm{pred}}=\SI{0.5}{s}$.
The cost-function weights are set to $W_{\mathrm{ref}}=10$, $W_\mathrm{e}=0.1$, and $W_\mathrm{s}=\mathrm{diag}(10,10,0.1)$, and the lower bound on the oxygen excess ratio is set to $\lambda_{\min}=1.5$. 

\Cref{fig:Qmax_sweep_trajectory} shows the resulting trajectories for the discharge limit of $Q_{\max}=\SI{72}{As}$, $\SI{36}{As}$, $\SI{18}{As}$, $\SI{3.6}{As}$, and $\SI{0}{As}$. 
These values correspond to the amounts of charge that would be discharged by the maximum battery current for $\SI{2}{s}$, $\SI{1}{s}$, $\SI{0.5}{s}$, $\SI{0.1}{s}$, and $\SI{0}{s}$, respectively. 
As shown in \cref{fig:step_power_tracking}, the supplied power $P_\mathrm{sys}$ tracks the power demand without significant error for all values of $Q_\mathrm{max}$.
\Figref{fig:step_control_inputs} shows the time courses of the planned input variables: the compressor voltage $v_\mathrm{cm}$, the FC current $I_\mathrm{st}$, and the battery current $I_\mathrm{bat}$. 
The compressor voltage starts increasing before the demand increase at $t=\SI{2}{s}$.
This anticipatory behavior increases the oxygen flow to the FC stack and results from the use of the predicted power demand over the NMPC horizon. 
Moreover, for small values of $Q_{\max}$, the battery is temporarily charged before the load increase and discharged afterward.

\begin{figure}[!t]
    \centering
    \begin{subfigure}[t]{\linewidth}
        \centering
        \includegraphics[width=0.9\linewidth]{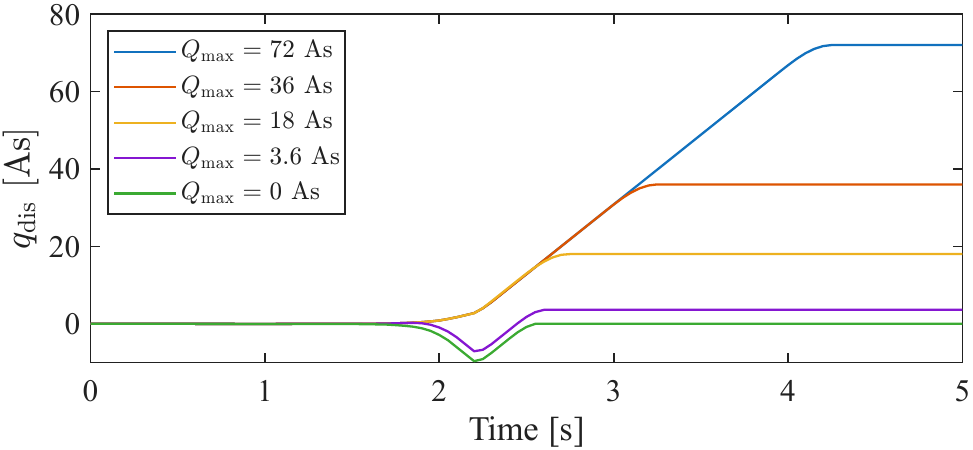}
        \caption{Time course of the state $q_\mathrm{dis}$}
        \label{fig:q_dis}
    \end{subfigure}
    \vspace{3mm}
    \begin{subfigure}[t]{\linewidth}
        \centering
        \includegraphics[width=0.9\linewidth]{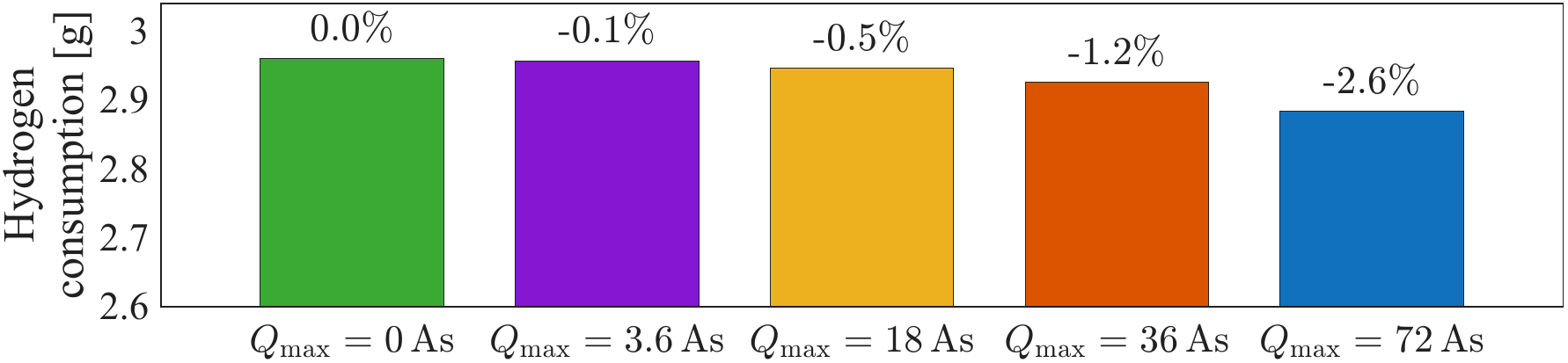}
        \caption{Hydrogen consumption for various settings of $Q_\mathrm{max}$}
        \label{fig:H2_consumption}
    \end{subfigure}

    \caption{Battery discharge and hydrogen consumption with IDC}
    \label{fig:discharge_and_h2}
\end{figure}

To further illustrate how the discharge limit $Q_\mathrm{max}$ affects battery utilization, \cref{fig:q_dis} shows the time courses of the accumulated battery discharge $q_\mathrm{dis}$. 
For small values of $Q_\mathrm{max}$, the battery is temporarily charged before the step increase in the demand, as indicated by the decrease in $q_\mathrm{dis}$, and the stored energy is subsequently discharged during the high-load period. 
This behavior is similar to a \emph{charge-sustaining} operation, where the battery is used primarily to shift energy within the interval while keeping the net discharge small. 
In contrast, for larger values of $Q_\mathrm{max}$, the battery is continuously utilized after the load increase and $q_\mathrm{dis}$ increases toward the specified discharge limit, corresponding to a \emph{charge-depleting} operation, in which the battery is actively discharged to reduce the FC load. 
This shows that the proposed trajectory planner naturally transitions between charge-sustaining and charge-depleting-like behaviors according to the discharge budget specified by $Q_\mathrm{max}$ in an adaptive manner.  

\Figref{fig:H2_consumption} shows the corresponding hydrogen consumption for different values of $Q_\mathrm{max}$. 
Increasing the allowable battery discharge consistently reduces hydrogen consumption, with a $\SI{2.6}{\%}$ reduction from $Q_\mathrm{max}=\SI{0}{As}$ to $\SI{72}{As}$.
More importantly, the results provide a quantitative relationship between the amount of battery discharge allocated to an interval and the resulting hydrogen consumption while accounting for the transient dynamics of the FC air-supply system.
As illustrated in \cref{fig:control_structure}, this relationship constitutes the key information exchanged between the low-level NMPC-based trajectory planner and the high-level SOC planner. 
The high-level SOC planner can specify the interval-level battery allocation through $Q_\mathrm{max}$, and the corresponding hydrogen consumption can be evaluated by the low-level NMPC.
By collecting this relationship under different predicted driving conditions through offline simulations or online operation, training data can be constructed for learning-based long-term energy management.
For example, an RL-based planner can learn how to allocate the available discharge budget among driving segments from these data, as in existing learning-based EMS frameworks such as~\cite{Sun2020}.
While such existing approaches do not explicitly account for the efficiency impact of the fast FC air-supply transients considered here, the proposed IDC framework allows this transient effect to be embedded in the data used for long-term planning through the low-level NMPC.

\subsection{Comparison with Existing Approaches}

\begin{figure}[!t]
    \centering
    \includegraphics[width=0.9\linewidth]{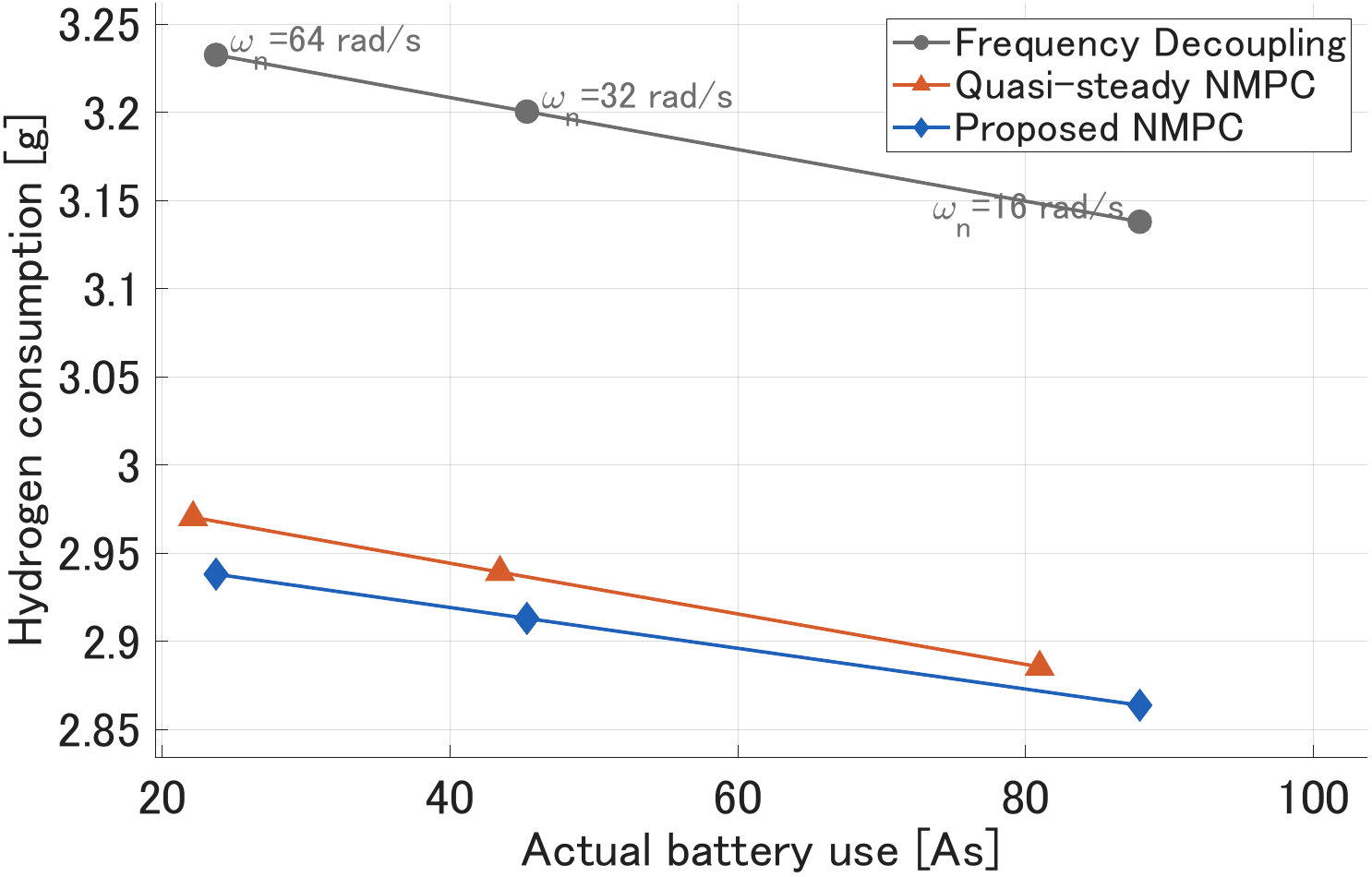}
    \caption{Hydrogen consumption versus actual battery usage}
    \label{fig:hydrogen_tradeoff}
\end{figure}

Next, the proposed trajectory planner is compared with two baseline power-allocation approaches using the same step-wise demand profile.
The first baseline is a frequency-decoupling strategy, in which the low-frequency component is assigned to the FC system and the remaining component is supplied by the battery.
The FC air supply is then controlled separately by NMPC, following the architecture used for FC air-supply control~\cite{Ouyang2017}.
The second baseline is an ablation of the proposed trajectory planner, referred to as quasi-steady NMPC, which performs predictive power allocation between the FC and battery but assumes their steady-state values for the FC air-supply states.
This also corresponds to the modeling simplification commonly adopted in NMPC-based energy-management studies~\cite{Pereira2021,Anbarasu2022,Jia2023}.
For the frequency-decoupling strategy, the filter frequency is varied as $\omega_n=\SI{16}{rad/s}$, $\SI{32}{rad/s}$, and $\SI{64}{rad/s}$, resulting in different amounts of battery usage.
For each case, the battery usage by the frequency-decoupling strategy is used as $Q_{\max}$ for the proposed method and the quasi-steady NMPC.
\Cref{fig:hydrogen_tradeoff} compares the resulting hydrogen consumption against the actual battery discharge.
The proposed method achieves the lowest hydrogen consumption at all three battery-use levels, reducing hydrogen consumption by  $8.7$--$9.1\%$ compared with frequency decoupling and by  $0.75$--$1.09\%$ compared with the quasi-steady NMPC. 

\begin{figure}[!t]
    \centering
    \includegraphics[width=0.98\linewidth]{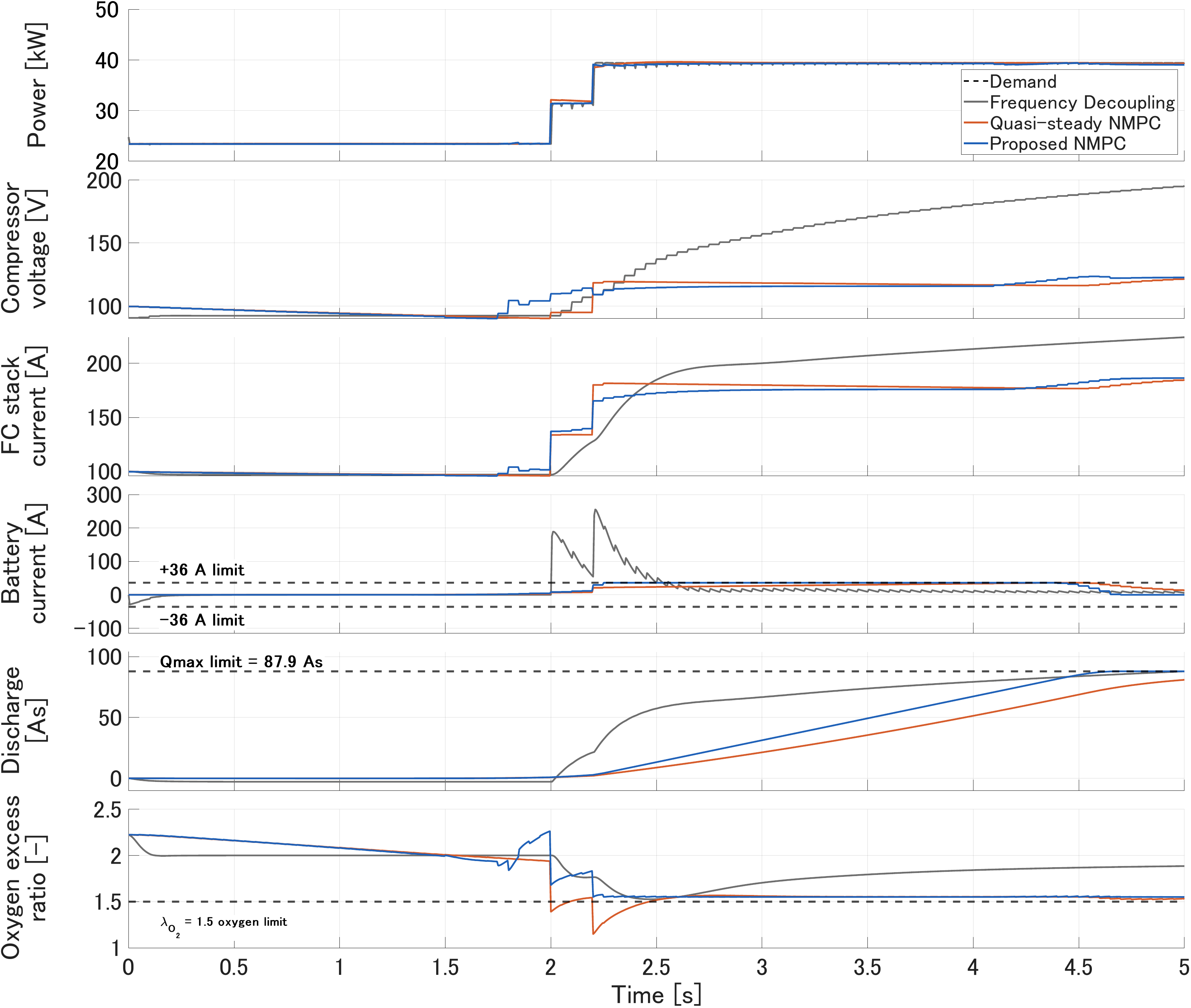}
    \caption{Responses of the three methods for $\omega_n=\SI{16}{rad/s}$}
    \label{fig:three_method_waveforms}
\end{figure}

The differences among the three approaches become more apparent when their transient responses are examined.
\Cref{fig:three_method_waveforms} shows a representative comparison for the case of $\omega_n=\SI{16}{rad/s}$. 
With frequency decoupling, the rapid change in the power demand is compensated largely by the battery, causing the battery current to exceed its prescribed limit.
The quasi-steady NMPC explicitly incorporates the battery-current constraint and therefore avoids the excessive battery-current peak.
However, because the transient air-supply dynamics are neglected in its prediction model, the oxygen flow cannot respond sufficiently fast to the increase in FC stack current, causing the oxygen excess ratio to violate its lower bound.
In contrast, the proposed trajectory planner predicts the air-supply dynamics and increases the compressor voltage before the demand changes, thereby building up the air flow in preparation for the subsequent increase in the FC stack current.
Consequently, it accommodates the rapid load changes while satisfying both the battery-current and oxygen-excess-ratio constraints.
With conventional approaches, maintaining the oxygen-excess-ratio constraint during such rapid load changes would require a slower FC response, and the resulting power deficit would need to be covered by additional battery power capability or a high-power storage device such as a supercapacitor.
By exploiting active air-supply control, the proposed method can reduce the need for such additional storage capability.

\subsection{UDDS-Based Evaluation and Real-Time Feasibility}

\begin{figure}[!t]
    \centering
    \includegraphics[width=0.98\linewidth]{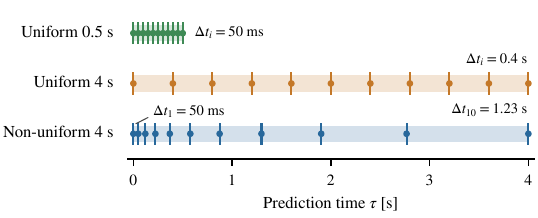}
    \caption{Non-uniform horizon used in the UDDS evaluation}
    \label{fig:udds_horizon_grids}
\end{figure}

Finally, the proposed trajectory planner is evaluated using a representative microtrip extracted from the UDDS.
This case also examines the role of the non-uniform prediction horizon, since effective allocation of the  battery discharge requires sufficient look-ahead while the NMPC must be solved within the sampling period of $T_s=\SI{50}{ms}$.
The selected segment contains four major load-increase events over approximately $\SI{50}{s}$, which are treated as four IDC intervals.
The total battery-discharge budget is set in proportion to the traction energy at a rate of \SI{0.4}{As/kJ}, yielding $\SI{120.7}{As}$, and is distributed among the four intervals according to their respective traction-energy demands.
To compare prediction length and temporal resolution, three prediction settings with $N=10$ are compared: 
the uniform $\SI{0.5}{s}$ prediction horizon used in the preceding experiments, a uniform $\SI{4}{s}$ horizon with a sampling interval of $\SI{400}{ms}$, 
and the proposed non-uniform $\SI{4}{s}$ horizon with finer resolution in the near future and coarser resolution farther ahead, as illustrated in \cref{fig:udds_horizon_grids}.
The maximum number of DDP iterations is set to 50 for both uniform-horizon cases, whereas the non-uniform case uses 15 iterations so that the optimization can be completed in real time.   
The computation time is measured on a laptop with an Intel(R) Core Ultra 7 255H (2.00 GHz) and 32.0 GB RAM. 

\begin{figure}[!t]
    \centering
    \includegraphics[width=0.95\linewidth]{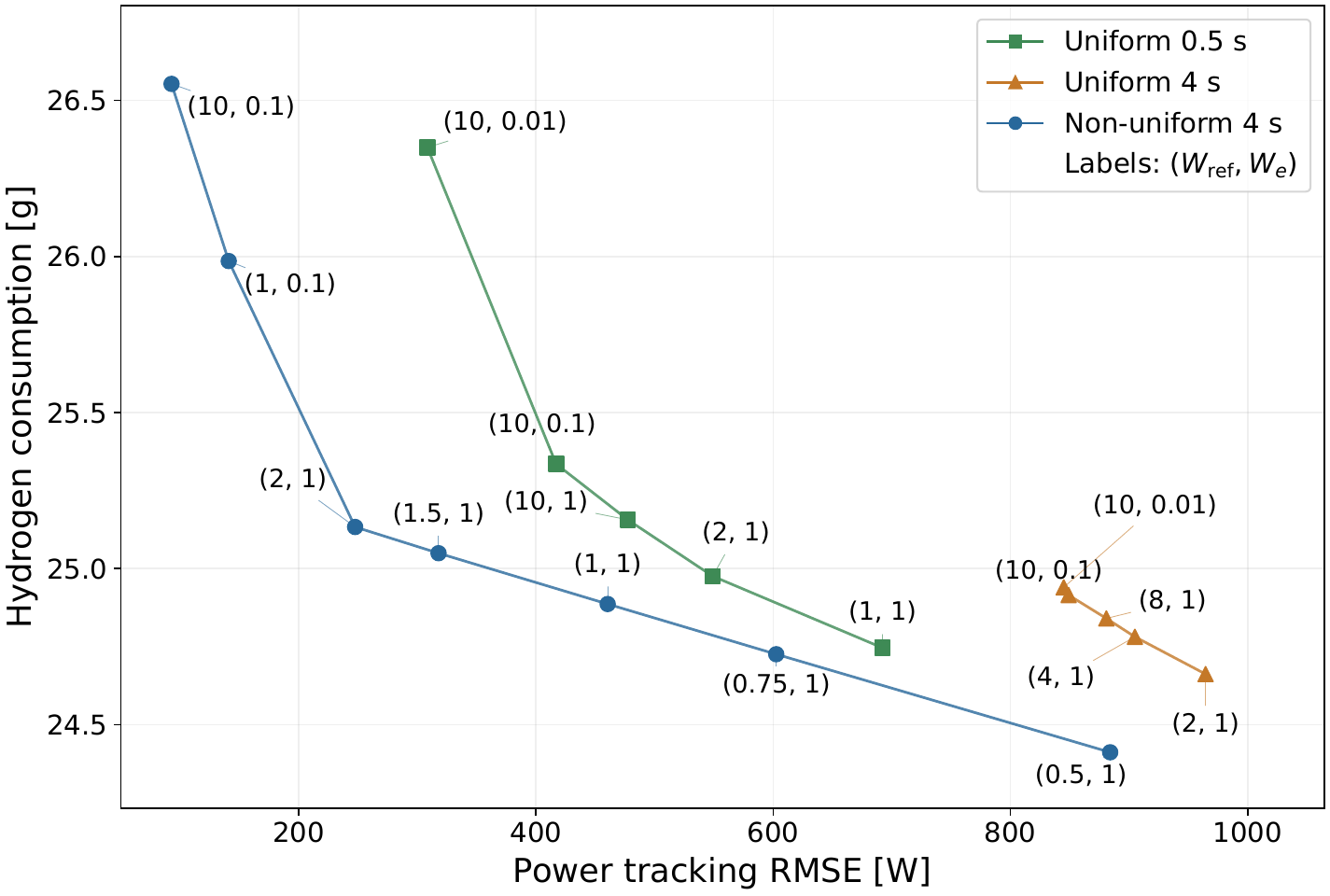}
    \caption{Trade-off of hydrogen consumption and tracking error}
    \label{fig:udds_tradeoffs}
\end{figure}

\Cref{fig:udds_tradeoffs} compares the trade-off between hydrogen consumption and power-tracking RMSE obtained by varying the cost-function weights, where only the non-dominated Pareto solutions are shown. The proposed non-uniform $4$ s horizon consistently provides a more favorable trade-off than both uniform-horizon settings. 
In particular, simply extending the uniform prediction horizon to $4$ s using coarse $\SI{400}{ms}$ discretization does not achieve comparable performance, indicating that both extended look-ahead and fine near-term resolution are important. 

\begin{figure}[!t]
    \centering
    \includegraphics[width=0.98\linewidth]{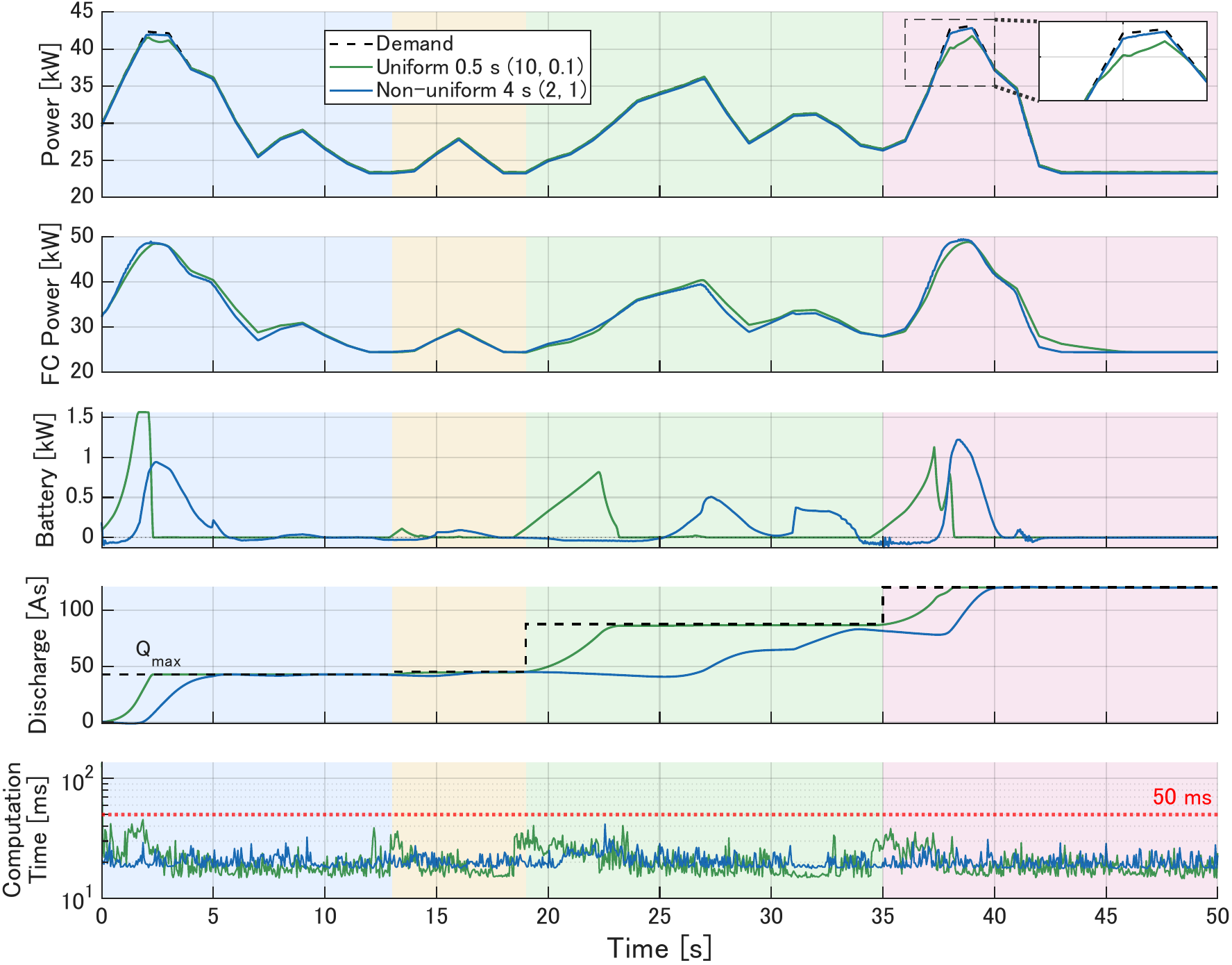}
    \caption{Representative UDDS responses and computation time}
    \label{fig:udds_waveforms}
\end{figure}

\Cref{fig:udds_waveforms} shows representative responses for the uniform \SI{0.5}{s} horizon with $(W_{\mathrm{ref}}, W_e)=(10,0.1)$ and the non-uniform \SI{4}{s} horizon with $(W_{\mathrm{ref}}, W_e)=(2,1)$, including battery discharge across the four IDC intervals.
A notable difference appears in the temporal use of the battery. 
With the short $\SI{0.5}{s}$ horizon, the battery is used relatively early in response to near-term demand variations in a myopic way. 
In contrast, the non-uniform $\SI{4}{s}$ horizon preserves the discharge budget for subsequent demand peaks and even introduces a small charging action in the fourth IDC interval before discharging around the high-load event. 
This improved allocation of the limited battery budget allows the non-uniform $\SI{4}{s}$ case to track rapid demand changes more closely, whereas the uniform $\SI{0.5}{s}$ case exhibits noticeable tracking errors. 
The computation time also remains below the $\SI{50}{ms}$ update interval throughout the simulation.
These results demonstrate that the extended look-ahead of the non-uniform horizon enables more effective battery utilization and improved tracking performance while maintaining low hydrogen consumption and computation time.

\FloatBarrier
\section{Conclusions} \label{sec:conclusion}

This paper proposed a hierarchical energy management framework for FC plug-in hybrid electric vehicles that coordinates long-term battery utilization with short-term power allocation while explicitly accounting for the transient dynamics of the fuel cell air-supply system. 
The proposed Interval Discharge Coordination (IDC) provides an interface between the two time scales by specifying an interval-level battery discharge budget to the NMPC-based trajectory planner and providing the resulting transient-aware relationship between battery utilization and hydrogen consumption to the high-level SOC planner.
Numerical simulations demonstrated that the proposed trajectory planner reduces hydrogen consumption while satisfying both the battery-current limit and the oxygen-excess-ratio constraint during rapid load changes, in contrast to conventional power-allocation strategies. 
The proposed non-uniform prediction horizon also enabled longer look-ahead while maintaining computation within the 50 ms controller sampling period.

Future work will focus on developing the high-level SOC planner using the transient-aware data generated through the proposed IDC framework. 
Robustness against power-demand prediction errors and model uncertainty should also be investigated, together with implementation of the vehicle-speed predictor, state observer, and low-level tracking controllers.

\section*{Acknowledgments}
This work was supported in part by JSPS KAKENHI Grant Numbers 26K07557 and 26K03232.
Generative AI tools (GPT-6.1-sol, OpenAI, and Claude Opus 5.5, Anthropic) were used to assist with code implementation, figure preparation, and language editing of the manuscript.
The authors designed the study and experiments, developed and verified the code, and interpreted the results, and take full responsibility for the content of this paper.

\section*{Disclosure statement}
The authors report there are no competing interests to declare.

\section*{Data availability statement}
The simulation code and data that support the findings of this study are openly available at \url{https://github.com/hoshino06/fcv-mpc-energy-management}.

\small
\bibliographystyle{unsrtnat-nocase}
\bibliography{reference}

\end{document}